\documentclass[pdflatex,sn-nature]{sn-jnl}

\usepackage{graphicx}%
\usepackage{multirow}%
\usepackage{amsmath,amssymb,amsfonts}%
\usepackage{amsthm}%
\usepackage{mathrsfs}%
\usepackage[title]{appendix}%
\usepackage{xcolor}%
\usepackage{textcomp}%
\usepackage{manyfoot}%
\usepackage{booktabs}%
\usepackage{algorithm}%
\usepackage{algorithmicx}%
\usepackage{algpseudocode}%
\usepackage{listings}%
\usepackage{gensymb}%

\theoremstyle{thmstyleone}%
\theoremstyle{thmstyletwo}%

\theoremstyle{thmstylethree}%

\begin{document}

\title[Reconstructing Arctic Sea Ice]{A multidecadal resolution-enhanced Arctic Sea Ice record from Generative AI}

\author*[1,3]{\fnm{Are Frode} \sur{Kvanum}}\email{arefk@met.no}
\author[1,3]{\fnm{Malte} \sur{M{\"u}ller}}
\author[1]{\fnm{Cyril} \sur{Palerme}}
\author[3]{\fnm{Matteo Crespin} \sur{Jouan}}
\author[2]{\fnm{Thomas} \sur{Lavergne}}

\affil*[1]{\orgdiv{Development Centre for Weather Forecasting}, \orgname{Norwegian Meteorological Institute}, \orgaddress{\street{Henrik Mohns plass 1}, \city{Oslo}, \postcode{0371}, \state{Oslo}, \country{Norway}}}

\affil[2]{\orgdiv{Ocean Department}, \orgname{Norwegian Meteorological Institute}, \orgaddress{\street{Henrik Mohns plass 1}, \city{Oslo}, \postcode{0371}, \state{Oslo}, \country{Norway}}}

\affil[3]{\orgdiv{Department of Geosciences}, \orgname{University of Oslo}, \orgaddress{\street{Sem S\ae lands vei 1}, \city{Oslo}, \postcode{0371}, \state{Oslo}, \country{Norway}}}

\abstract{
    Passive-microwave satellite observations in the Arctic are the most important data sources for long, continuous sea-ice records, providing more than four decades of uninterrupted Arctic observations \cite{Lavergne2019}. These records provide far-reaching support for Arctic science, including sea-ice decline \cite{Rampal2009, Kwok2018}, ecosystem vulnerability \cite{Khopkar2026}, climate response \cite{Maykut1978, Maslanik1995, Screen2010, Rantanen2022} and human activities \cite{Huntington2017, Mueller2023}. Despite the length of current records, they are limited to coarse spatial resolutions, and our ability to investigate fine-scale variability from passive-microwave observations has only been possible since 2002 \cite{Spreen2008}.

	Here we use conditional generative machine learning to overcome the resolution limitations of historical satellite observations by reconstructing high-resolution, AMSR-like multi-frequency brightness temperatures from historical SSM/I observations. Our model skillfully reproduces fine-scale spatial structure from modern satellite observations, and represents uncertainty through an ensemble of plausible high-resolution realizations. Our high-resolution reconstruction exhibits smaller sea-ice extent than existing records, which has implications for climate data records \cite{Mueller2022}.
    
	Our new satellite downscaling framework extends modern passive-microwave capabilities back to 1987, establishing a consistent high-resolution satellite record that spans more than three decades and provides spatial scales that were previously inaccessible in historical observations. Through this work, we provide a prospective path to recover previously inaccessible spatial scales from historical satellite records using modern satellite improvements with generative machine learning.}


\maketitle

\section{Main}\label{sec:introduction}
Sea ice is an essential component of the regional and global climate system, influencing surface albedo \cite{Curry1995}, ocean heat uptake \cite{Perovich2007}, brine rejection \cite{Worster2015}, deep-water formation \cite{Aagaard1985} and atmosphere-ocean heat and moisture exchange \cite{Maykut1978}. Sea-ice concentration has been routinely derived from satellite passive-microwave radiometers since the 1980s \cite{Meier2014, Lavergne2019}. These records have quantified the response of Arctic sea ice to climate warming and informed projections of nearly ice-free conditions in the coming decades \cite{Serreze2018, Jahn2024}. The Global Climate Observing System (GCOS) recognized sea-ice concentration as an essential climate variable \cite{GCOS2022}, supporting both climate monitoring and services for maritime activities \cite{Fetterer2004, Copeland2024}.

However, the coarse footprints of early passive-microwave sensors obscure small-scale structure within the sea-ice cover. Newer passive-microwave platforms partly address this by resolving open-water fraction at finer scales \cite{Kern2022}. Higher-resolution measurements sharpen the sea-ice edge and enable the detection of leads, narrow fractures of open water within the ice pack \cite{Roehrs2012}. These small-scale openings in the sea-ice cover modulate local meteorology via winter heat release and summer heat uptake \cite{Smith1990, Marcq2012}, and can influence pan-Arctic surface air temperature despite covering up to only $12\%$ of the ice cover \cite{Tian2025}. As sea ice becomes thinner, less perennial, and more mobile \cite{Rampal2009, Kwok2018}, the atmosphere becomes more sensitive to ice cover composition \cite{Luepkes2008}, with open-water heat loss up to two orders of magnitude larger than over thick ice \cite{Maykut1978}. High-resolution sea-ice information is therefore important for representing the Arctic surface energy budget in climate and weather models \cite{Maslanik1995, Batrak2018, Uhlikova2024}.

We treat the reconstruction of unresolved small-scale structure from satellite sensors as an underdetermined, probabilistic problem. Coarse-resolution Special Sensor Microwave/Imager and Special Sensor Microwave Imager/Sounder (SSM/IS) observations extend back several decades, first launched in 1987 \cite{Lavergne2019}. Higher-resolution passive microwave measurements were achieved with the Advanced Microwave Scanning Radiometer (AMSR) platform in 2002, yielding improved sea-ice fidelity albeit at a shorter record length \cite{Spreen2008, Roehrs2012}. For sufficient analysis of sea ice, GCOS requires resolutions beyond 25 km, ideally targeting 5 km \cite{GCOS2025}. Here, we use a conditional generative diffusion model (Methods \ref{sec:methods-diffusion}) to learn the relationship between these two passive-microwave satellite platforms and to produce a consistent, AMSR-like record across satellite generations. 

\section{Bridging an observational gap}
\begin{figure}[!htpb]
	\centering
	\includegraphics[width=\textwidth]{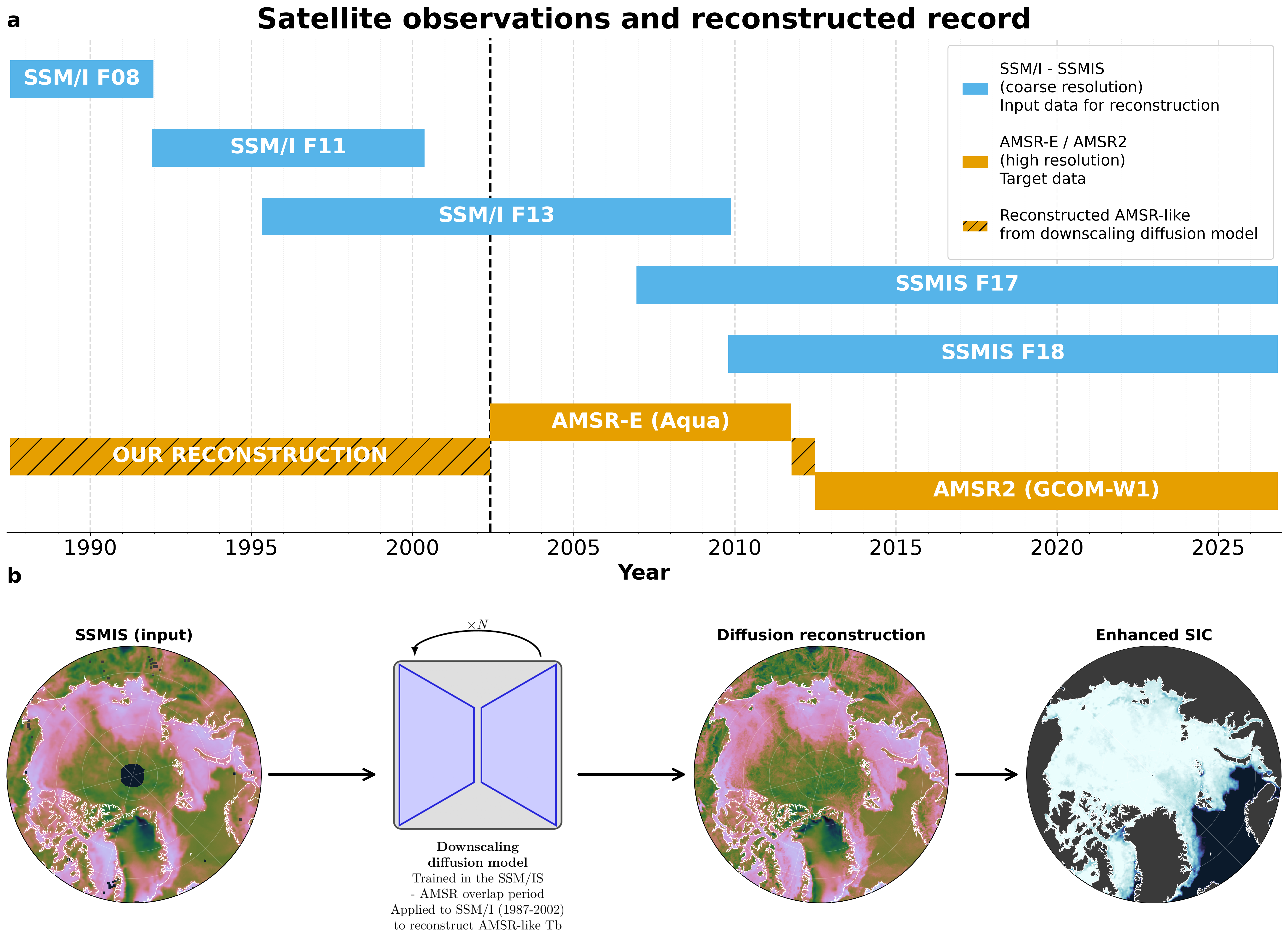}
	\caption{\textbf{Historical reconstruction of AMSR-like brightness temperatures and sea-ice concentration.} \textbf{a} Satellite coverage for the existing climate data records NSIDC-0001 (SSM/IS) and AMSR Unified (Methods \ref{sec:methods-dataset}). Our extended reconstruction is categorized as an AMSR-like record, sharing distributional properties with AMSR (Methods \ref{sec:methods-formalism}) and covers periods where AMSR observations are unavailable (1987 \textendash{} 2002 and 2011). \textbf{b} Coarse resolution SSM/IS data at 25 km is downscaled to 12.5 km using our diffusion model. Applying the NASA Team algorithm, higher resolution sea ice at 12.5 km resolution is computed from the enhanced scene.}
	\label{fig:1}
\end{figure}

Sea ice regulates the climate system, and differences in prescribed sea ice cause differences in the Arctic surface energy budget between climate products \cite{Uhlikova2024}. Changes in sea-ice variability within a climate reanalysis can also be attributed to changes in prescribed sea ice caused by a swap in data sources \cite{Mueller2022}, which can have cascading effects on the energy budget. Our diffusion model extends high-resolution AMSR-like multi-frequency brightness temperatures and the sea-ice products derived from them into the pre-AMSR period before 2002. We also bridge the nine-month gap during the transition from AMSR-E to AMSR2 (October 2011 - July 2012). Combining these reconstructions with the existing AMSR record yields a consistent 38-year AMSR-like brightness-temperature record for 1987-2024, extending the period by 17 years and providing a pathway for aligning existing satellite radiances with the high spatial-resolution requirements of GCOS \cite{GCOS2025} (Fig. \ref{fig:1}).

Machine learning has substantially advanced our ability to infer plausible fine-scale details in low-resolution natural images \cite{Moser2023}. For satellite imagery, existing resolution-enhancement methods use instrument characteristics \cite{Long1998} or statistical relationships \cite{Favrichon2021}, but large-scale adoption remains limited. Data-driven approaches have recently produced realistic fine-scale structures for climate \cite{Addison2022}, atmospheric \cite{Mardani2025} and satellite \cite{Xiang2025} data, yielding promising perceptual quality at low computational costs \cite{Rampal2024}. Our diffusion model trained on AMSR-E and AMSR2 generates AMSR-like high-resolution pan-Arctic brightness temperatures from spectrally similar lower-resolution SSM/IS passive-microwave observations, based on overlapping measurements from both satellite platforms available since 2002. The model simultaneously reconstructs four 12.5 km and one 6.25 km satellite channel (Extended Data Table \ref{etab:1}), and distinct realizations can be drawn from the same input state. By sampling multiple AMSR-like states, the ensemble represents uncertainty associated with fine-scale structure not uniquely resolved by SSM/IS. Finally, as a stringent test of our reconstruction, we retrieve sea-ice concentration and leads using independently established algorithms. We provide further details in Section \ref{sec:methods}.

\section{A new high-resolution Arctic data record}
\begin{figure}[!htpb]
	\centering
	\includegraphics[width=\textwidth]{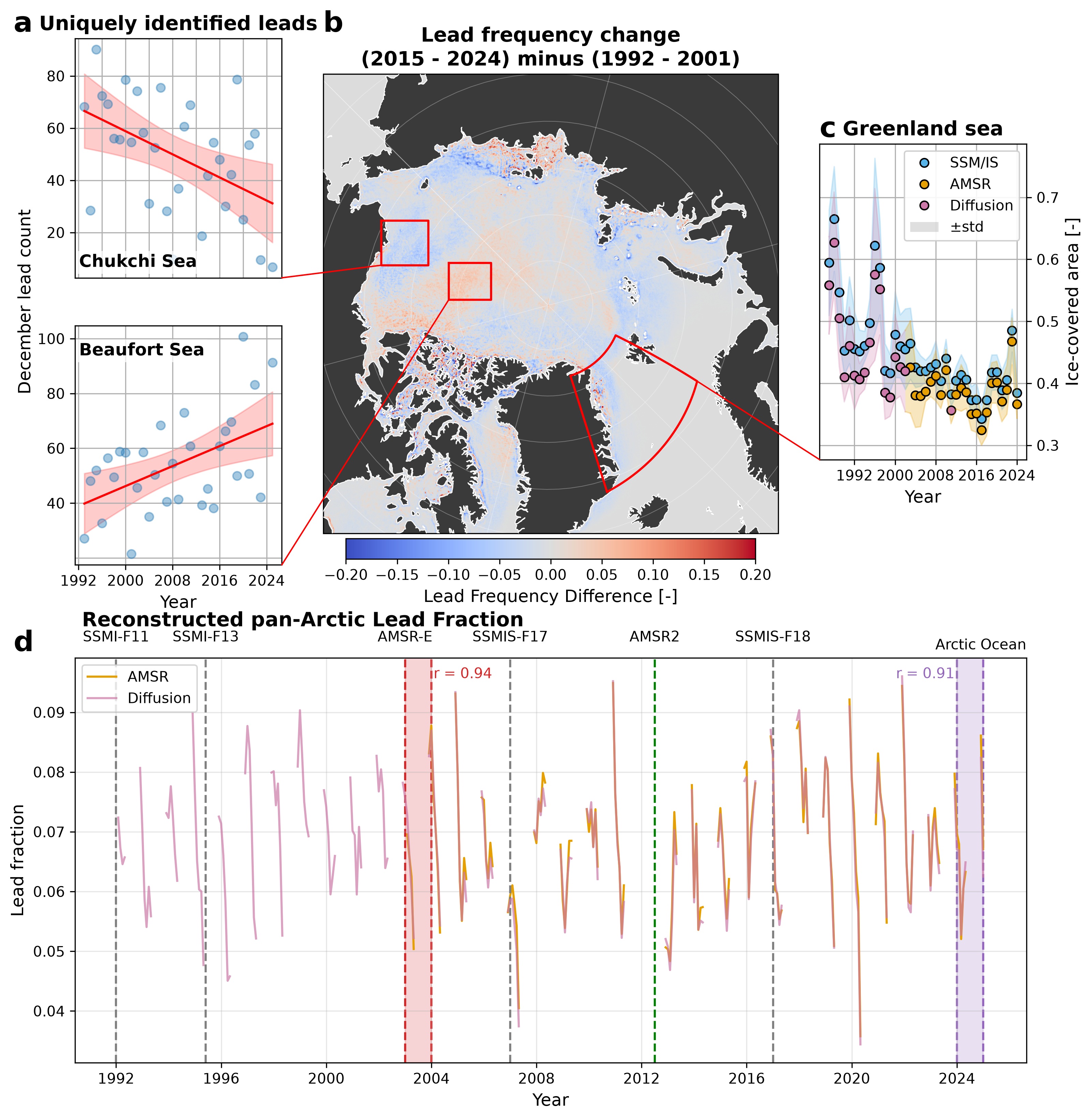}
	\caption{\textbf{A 38-year Arctic sea-ice record.} \textbf{a} Absolute count of unique leads in December for two subdomains covering the Chukchi Sea (top) and Beaufort Sea (bottom). The trend line is plotted with a $95 \%$ confidence interval on the fitted mean. \textbf{b} Pan-Arctic difference in lead frequency (fraction of days with a lead detection) at 6.25 km spatial resolution between two 10-year periods, our newly extended record (1992 - 2001); and the last 10 years in our dataset (2015 - 2024). \textbf{c} Mean ice-cover area fraction $(\text{SIC} \geq 15\%)$ for the Greenland Sea from November to January (NDJ) with a $1$ standard deviation shaded band. \textbf{d} Reconstructed lead area fraction defined as the ratio of detected lead area divided by the closed ice cover area. Pearson correlation coefficient (r) is computed from the two test sets (red: 2003, purple: 2024) from daily lead values as indicated by the shaded regions. The lead-record starts in 1992 coinciding with the availability of 89v GHz observations starting with SSM/I-F11.}
	\label{fig:2}
\end{figure}

We illustrate the potential scientific uses of our record with a pan-Arctic analysis of wintertime sea-ice concentration and leads (Fig. \ref{fig:2}).

Historical SSM/I ice-cover fraction $(\text{SIC} \geq 15\%)$ measurements in the Greenland Sea (1987 \textendash{} 2022) are $4$ percentage points higher than from AMSR-like reconstructions (Fig. \ref{fig:2} \textbf{c}). Observed AMSR retains the $4$ percentage point sea-ice cover difference with SSM/I, and is reduced to $2$ percentage points immediately following the transition to SSMIS. This difference will influence surface energy fluxes with a potential impact on boundary layer temperatures of the order of 10 degrees when sea-ice products are exchanged between model or reanalysis configurations \cite{Luepkes2008}. On the pan-Arctic scale, SSM/I sea ice minimum is $1.4 \text{ million km}^2$ larger on average than our reconstruction (Extended Data Fig. \ref{efig:sie}).

Spatial patterns of wintertime lead frequency differences between the first (1992 \textendash{} 2001) and last (2015 \textendash{} 2024) ten-year periods of the lead record show negative changes along the marginal ice zone of the European Arctic, extending along the coast of Siberia (Fig. \ref{fig:2} \textbf{b}). Additionally, the Chukchi/Western Beaufort Sea show tendencies of negative lead frequency change. Comparatively, the central Arctic exhibits positive change in lead frequency, which extends into the northeastern Beaufort Sea.

Our reconstructed record enables multi-decadal analyses of Arctic sea-ice leads at previously inaccessible scales \cite{Roehrs2012}. For instance, we investigate the spatial patterns in Fig. \ref{fig:2} \textbf{b} by counting the unique occurrences of leads in December when the central Arctic tends to be fully covered by ice. The two subdomains are characterized by either positive (Beaufort Sea) or negative (Chukchi Sea) lead change.

In the Beaufort Sea, the estimated increase of 0.9 leads per year is statistically distinguishable from zero (two-sided t-test, $p = 0.005$, Fig. \ref{fig:2} \textbf{a}). The estimated Chukchi Sea December lead count significantly decreases by 1.1 leads per year (two-sided t-test, $p = 0.007$, Fig. \ref{fig:2} \textbf{a}). Note that the linear trend (year) explains approximately $23\%$ of the interannual variability $(R^2 = 0.23)$ which indicates that the remaining variability of wintertime lead change is driven by mechanisms and observational uncertainties currently unaccounted for.

The pan-Arctic sea-ice leads derived from our reconstructed record show consistent behavior with leads derived from AMSR observations (Fig. \ref{fig:2} \textbf{d}). Lead fraction estimated from our reconstruction differs from observed AMSR lead-fraction by $1\%$ when validated against the held-out years of 2003 and 2024 (Extended Data Fig. \ref{efig:scatter}). Moreover, the extended lead area fraction follows previously established temporal patterns from AMSR \cite{Li2022}, MODIS \cite{Hoffman2022} and model simulations \cite{Wang2016}. Although the pan-Arctic lead area fraction shows no clear wintertime trend, the reconstructed record suggests regional changes in lead occurrence that merit further investigation and independent confirmation.

\section{Downscaling recovers observed statistics}
\begin{figure}[!htpb]
	\centering
	\includegraphics[width=\textwidth]{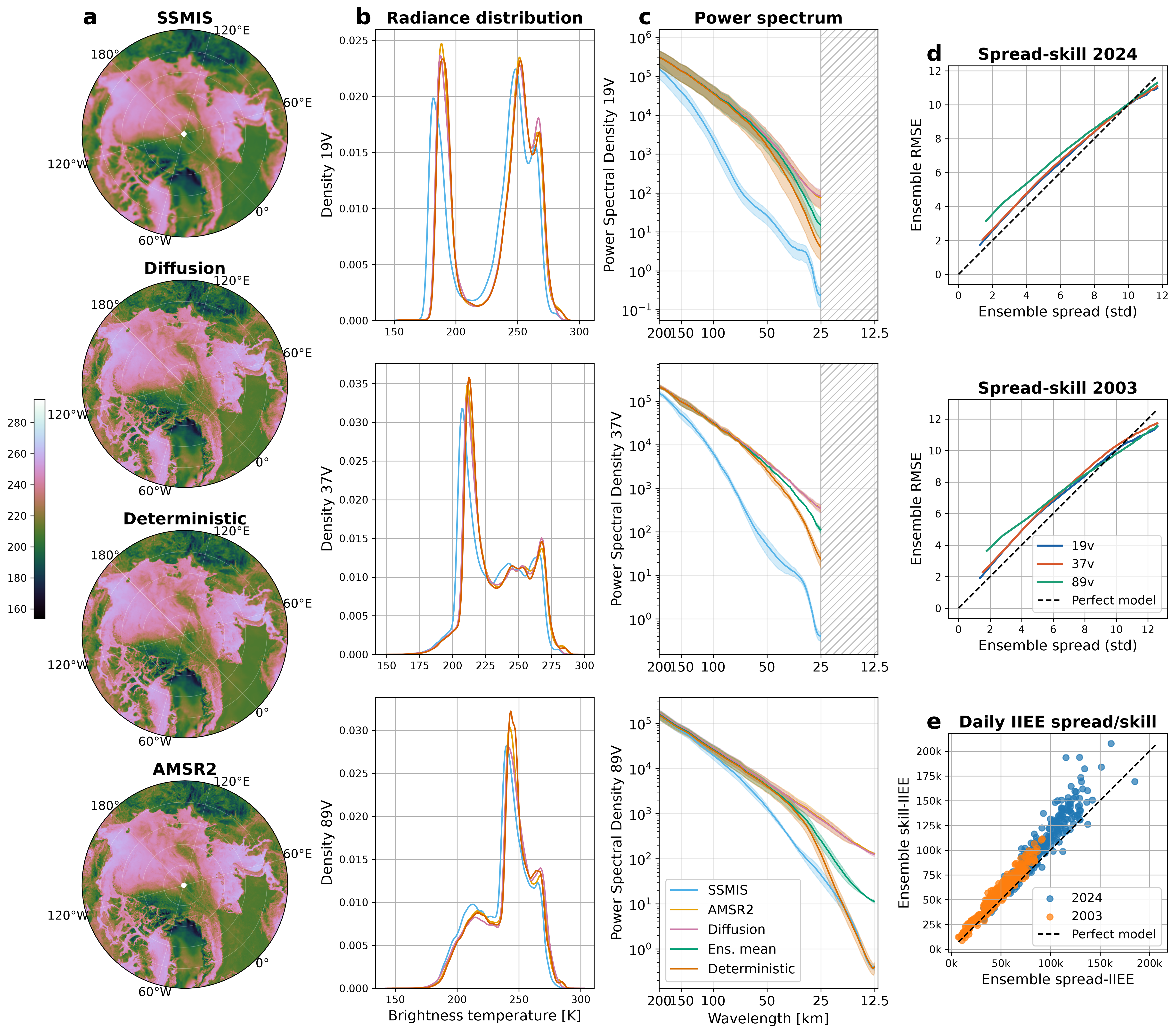}
	\caption{\textbf{Fidelity of the reconstruction.} \textbf{a} 37v GHz brightness temperatures from SSMIS-F18, Diffusion (single member), Deterministic baseline and AMSR2 for the 28th of March 2024. \textbf{b} Distributions of 19v, 37v and 89v GHz brightness temperatures for the shown scene. \textbf{c} The mean power spectrum for the 19v, 37v and 89v GHz channels over the test period of 2024 compared for SSMIS, AMSR2, Diffusion (single member and Ens. mean) and the baseline Deterministic U\textendash{}ViT. Shaded bands denote the 95\% confidence interval. \textbf{d} Binned spread-skill (ensemble RMSE with ensemble spread) for the three considered channels, for the two test sets 2024 (top) and 2003 (bottom). \textbf{e} Spread-skill scatterplots over the two test sets of daily Integrated Ice Edge Error (IIEE) measurements.}
	\label{fig:3}
\end{figure}

We train the underlying denoising architecture of the diffusion model (U\textendash{}ViT, Methods \ref{sec:method_baseline}) as a standalone deterministic baseline. Both the diffusion model and baseline produce AMSR-like brightness temperatures with finer structure than the coarse resolution input (Fig. \ref{fig:3} \textbf{a}). Comparing a single diffusion member with the deterministic baseline suggests a similar appearance, however, slight degradation in perceptual quality can be seen in the baseline reconstruction whereas the diffusion reconstruction appears visually similar to the target. The qualitative inspection shows that a deterministic U\textendash{}ViT provides a strong baseline, capable of reconstructing spatial scales beyond what is contained in the input while only requiring one neural network evaluation. Nevertheless, the comparison demonstrates that optimizing for a pixel-wise summary statistic objective such as the mean squared reconstruction error provides a smoother solution representing a mean state of many plausible solutions \cite{Ledig2016}.

Both generative and deterministic models reproduce an AMSR-like brightness temperature distribution (Fig. \ref{fig:3} \textbf{b}, Extended Data Table \ref{etab:wd}), showing that distribution matching alone is insufficient to reproduce the fine-scale structures captured by AMSR. Diffusion reconstructions closely match AMSR2 power spectra, significantly improving small-scale feature estimation compared to coarser resolution SSMIS (Fig. \ref{fig:3} \textbf{c}). The ensemble mean significantly exceeds the deterministic baseline at high frequencies. For 89v GHz, at twice the gridded resolution, the deterministic baseline enhances resolution only for scales $\geq25$ km and recovers structures beyond the input Nyquist limit. For lead retrievals this causes leads to broaden by $\sim 2$ km and under-sampled by $\sim 1613$ leads per scene (Extended Data Fig. \ref{efig:lead-stats}). By contrast, diffusion-generated 89v GHz radiances retain AMSR-like lead-scale variability.

In annual-mean RMSE, the ensemble mean provides the most skillful radiances overall (Extended Data Table \ref{etab:rmse}), while the deterministic baseline outperforms a single diffusion member. Individual diffusion members achieve the highest 89v GHz RMSE, consistent with increased atmospheric sensitivity and loss of positional predictability induced by satellite overpasses. Therefore the RMSE is consistent with the difficulty of evaluating plausible but non-unique fine-scale structures using pixel-wise error (Fig. \ref{fig:3} \textbf{c}). Additionally, skill score behavior indicate that both methods inherit some footprint from the SSM/IS input in the reconstructions.

The 12-member ensemble captures reconstruction variability (Fig. \ref{fig:3} \textbf{d}). In terms of pixel-level spread, accounting for texture and small-scale details, ensemble members behave slightly under-dispersive at low uncertainties and mildly over-dispersive at high uncertainty. Through distinct realizations of the sea ice edge (Fig. \ref{fig:3} \textbf{e}), ensemble spread scales with reconstruction difficulty, yet for reconstructions with the highest error the ensemble under-represents the ice edge uncertainty. Together, these results imply that ensemble members share large-scale structures with increasing fine-scale diversity where reconstruction errors are large. We tie this to the sampling behavior of the reverse diffusion process which resolves large-scale semantic structures early in the process, whereas individual pixel values are continuously reiterated throughout the entire reverse process such that fine-scale spread can scale with reconstruction uncertainty.

\section{Reconstructions allow sea-ice retrievals}
\begin{figure}[!htpb]
	\centering
	\includegraphics[width=\textwidth]{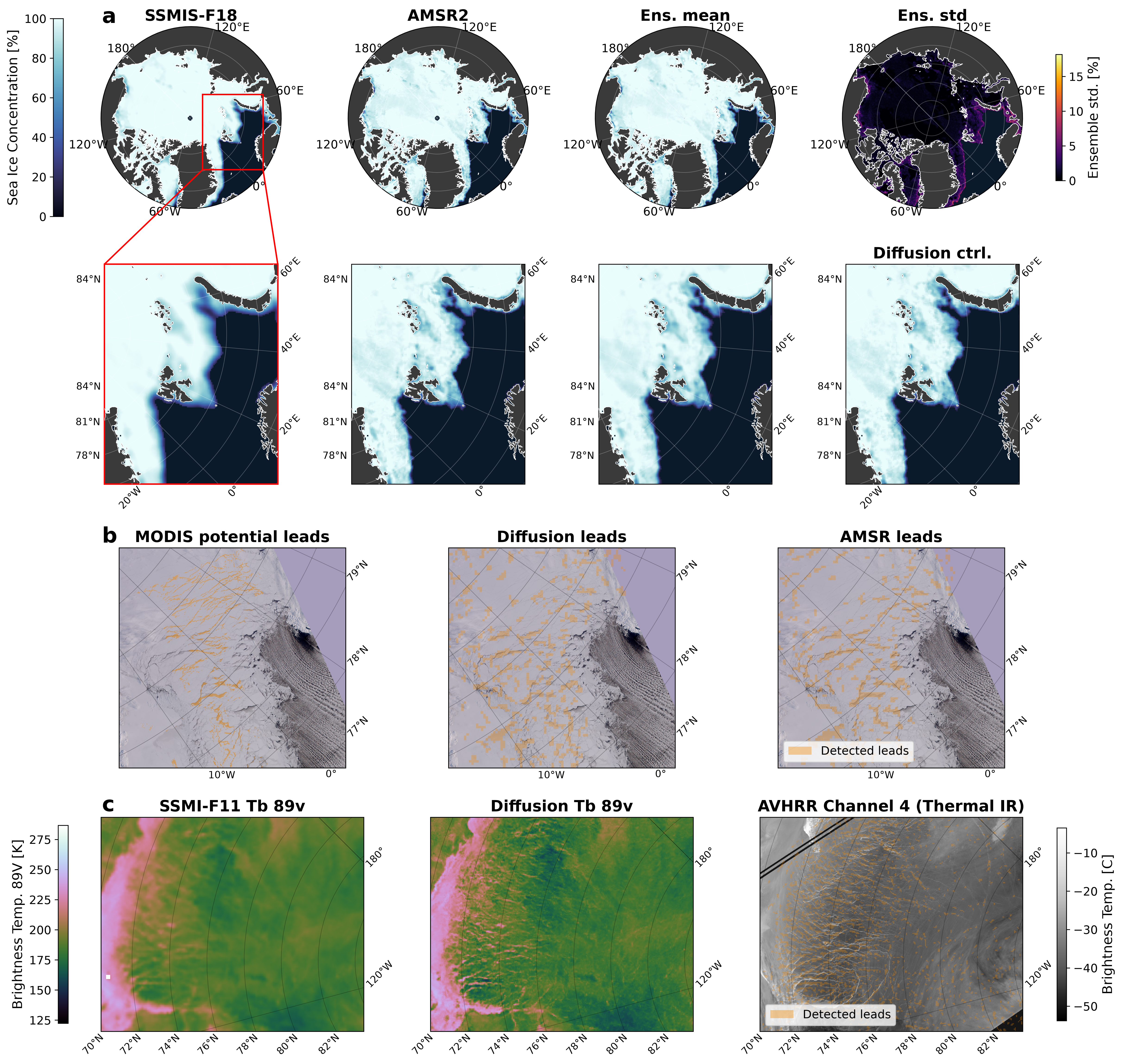}
	\caption{\textbf{Geophysical retrievals, reconstructed SIC and leads compared with existing records.} \textbf{a} Sea-ice concentration retrievals from SSMIS-F18, AMSR2, Diffusion Ens. mean and Diffusion Ens. std (computed over 12 Diffusion SIC retrievals) respectively for the 28th of March 2024. Zoomed-in subregion over the European Arctic, in  the same order as above. Diffusion ctrl. is the first (arbitrary) member. \textbf{b} Lead retrievals from MODIS, Diffusion (single member) and AMSR2 overlaid on a MODIS true color composite, also for the 28th of March 2024. \textbf{c} SSM/I-F11 and Diffusion (single member) 89v GHz scenes, as well as leads derived from the Diffusion (single member) scene overlaid on an AVHRR channel 4 retrieval for the 20th of January 1992, Beaufort Sea.}
	\label{fig:4}
\end{figure}

We assess whether reconstructed brightness temperatures support an established downstream application: Pan-Arctic sea-ice concentration (SIC) from the NASA Team algorithm \cite{Cavalieri1984} (Fig. \ref{fig:4} \textbf{a}), calibrated to match AMSR observations (Extended Data Table \ref{etab:2}). Relative to AMSR, reconstructed AMSR-like SIC slightly overestimates sea-ice area by $\approx0.3 - 0.5\%$ (Extended Data Fig. \ref{efig:sia}), which is within the sensitivity to NASA Team tiepoints and indicates that reconstructed radiances are well calibrated. The reconstructed SIC sharpens the ice edge and recovers more fine-scale structure than the coarse-resolution retrieval, approaching the AMSR reference. Regionally (Fig. \ref{fig:4} \textbf{a}, bottom row) the ice-edge position and level of detail are largely consistent across ensemble members, with the ensemble spread concentrating along the marginal ice zone and coastal openings where open water contrasts sea ice \cite{Comiso1997}. The relatively narrow uncertainty band suggests that reconstructed multi-frequency radiances appear collocated and that large scale structures remain constrained by the historical SSM/IS input with precise details represented probabilistically.

In order to demonstrate the scales we can analyze, we apply the Thin Ice Concentration (TIC) lead detection algorithm \cite{Roehrs2012} tuned to established AMSR radiances as a demanding test of whether the generated fine-scale structure has meaningful geophysical signatures (Fig. \ref{fig:4} \textbf{b}, \textbf{c}). MODIS-derived potential leads (Supplementary Section \ref{sec:sup-pot-leads}) and AMSR2 TIC indicate consistent lead occurrence in the East Greenland Sea as resolved by our diffusion model, but individual lead positions are noisier and less precisely placed. Diffusion leads are slightly narrower $(\sim 100 \text{ m})$ and overestimates lead count by 83 leads on average (Extended Data Fig. \ref{efig:lead-stats}), consistent with false-positive signatures from unrefined fine-scale noise leftover from sampling. Nevertheless, diffusion derived leads reproduce AMSR lead fraction with strong statistical agreement (Extended Data Fig. \ref{efig:scatter}). The 1992 AVHRR comparison provides additional qualitative evidence that reconstructed lead structures correspond to independently observed thermal anomalies preceding the training period by 11 years (Fig. \ref{fig:4} \textbf{c}). Overall, these SIC and lead retrievals indicate that our diffusion model samples likely AMSR details and generates locally coherent structures down to pixel-level scales.

\section{Discussion}
We extend AMSR-like multi-frequency brightness temperatures into 1987-2002 using a conditional diffusion model driven by historical SSM/IS observations. The generated fields reproduce key AMSR spatial, spectral and distributional properties, while sampling plausible fine-scale structure. Established sea-ice retrieval algorithms applied to these reconstructions produce sea-ice concentration and lead patterns broadly consistent with AMSR, illustrating how the reconstructed record could support historical analyses. By extending AMSR-derived SIC by 17 and leads by 12 years \cite{Roehrs2012, Broehan2014, Willmes2015, Reiser2020, Li2022, Hoffman2022}, these results enable new analyses of atmosphere, ocean and sea-ice cover interactions \cite{Batrak2018, Willmes2023}.

Downstream retrievals and analysis of power spectra indicate that a generative approach is necessary when the target contains structures not supported by the coarse-resolution input. Deterministic downscaling largely recovers the conditional mean, which is fundamentally inadequate when several high-resolution states correspond to the same input observation, and similar to the ensemble mean is sufficient only when the mean state matters. Sea-ice lead retrievals highlight the limitations of predicting the average of all possible outcomes, as small-scale structures needed to accurately contrast open water from closed ice are underrepresented. We have shown that a diffusion model closes this gap.

The generated ensemble uncertainty generally adheres to a well-calibrated model, which is constrained by historical observations for large scale structures.
Because downscaling is under-determined, the reconstructed record should not be interpreted as a direct measurement, rather the conditional distribution of possible AMSR-like states is most naturally interpreted probabilistically and statistically. 

We note that a design space analysis on training and sampling remains largely unexplored due to design complexity and associated heavy tuning cost \cite{Chase2026}. Although the speed of inference is not a main concern, considering that the approach is not to be run operationally in real time, the hyperparameter choices we made limit the design. Moreover, our downscaling diffusion model currently operates on temporally averaged daily mean values, whereas downstream terrestrial, oceanic and atmospheric applications tend to operate on individual swaths. Addressing the composition of swath data, which are neither collocated nor consistently gridded, in order to meet the grid requirements imposed by a diffusion model would extend the applications which could benefit from diffusion downscaling.

Future extensions of the proposed downscaling diffusion framework can be seen in conjunction with future satellite missions. As Copernicus prepares for the launch of CIMR towards the end of this decade, spatial resolutions of retrieved frequencies used to derive sea ice will nearly double in comparison to AMSR \cite{Fiorelli2026}, fully aligning with GCOS requirements \cite{GCOS2025}. However, such an improvement to observational capabilities comes at the expense of record length. As we have demonstrated with our downscaling diffusion model, periods of overlap between satellite generations can be used to map the capabilities of newer instruments into existing archives. Periods of overlap between satellite generations may therefore allow future missions to improve the spatial detail represented in historical archives, while retaining uncertainty about unresolved structure.

\section{Methods}\label{sec:methods}
\subsection{Training data}\label{sec:methods-dataset}
The dataset constructed for training our downscaling diffusion model consists of observed brightness temperatures (Tb) retrieved from multiple satellite sensors and missions. We obtain all Tb measurements from data records provided by the National Snow and Ice Data Center (NSIDC). The coarse resolution Tb measurements originate from the Special Sensor Microwave/Imager (SSM/I) flights F8, F11 and F13 as well as the Special Sensor Microwave Imager/Sounder (SSMIS) flights F17 and F18 on the Defense Meteorological Satellite Program (DMSP) collected in the DMSP SSM/I-SSMIS Daily Polar Gridded Brightness Temperatures, Version 6 data record \cite{Meier2021}. The higher resolution Tb measurements stem from the Advanced Microwave Scanning Radiometer for EOS (AMSR-E) aboard the NASA Aqua satellite and the Advanced Microwave Scanning Radiometer 2 (AMSR2) aboard the JAXA GCOM-W1 satellite, both collected from the AMSR-E/AMSR2 Unified L3 Daily Brightness Temperatures at 12.5 km and 6.25 km (AU\_SI12 \& AU\_SI6) \cite{Meier2018, Meier2018a}. Given our interest in investigating downstream geophysical applications in terms of sea-ice retrievals, we construct our dataset in line with the requirements of the NASA Team sea ice algorithm \cite{Cavalieri1984, Comiso1997} and the Lead detection algorithm \cite{Roehrs2012}. This results in the dataset consisting of both polarizations from the 19 GHz channel, and only the vertical polarization for the 23 GHz, 37 GHz and 89 GHz channels (Extended Data Table \ref{etab:1}).

Both data records provide the daily average of the ascending and descending Tb observations. Given \textit{n} ascending and \textit{m} descending orbits, the daily average is computed as

\begin{equation}
	\text{DAY} = \frac{\frac{\text{ASC}_1 + \text{ASC}_2 + \ldots + \text{ASC}_n}{n} + \frac{\text{DSC}_1 + \text{DSC}_2 + \ldots + \text{DSC}_m}{m}}{2}
\end{equation}

By working with daily averaged data, we ensure that the denoising diffusion model is operating on a spatially consistent grid. Daily averaging can also mitigate sea ice and atmospheric displacements caused by swath timing differences through spatial averaging, albeit at the expense of a slightly lower effective spatial resolution \cite{DuranMoro2024}.

The two NSIDC data records used to train the downscaling diffusion model are both provided on the NSIDC Northern Hemisphere Polar Stereographic projection. Hence the model domain covers the full Arctic basin, including surrounding landmasses. The projection extends south to 34.45\degree N on the side of the Atlantic side, and 30.98\degree N in the Pacific.

\subsection{Observational data for validation}
Two observational data sets are used to assess the consistency of leads derived from our reconstructed data record, the Advanced Very High Resolution Radiometer (AVHRR) and Moderate Resolution Imaging Spectroradiometer (MODIS).

The Advanced Very High Resolution Radiometer (AVHRR) on the National Oceanic and Atmospheric Administration (NOAA) satellites has been used since 1978 to observe ice extent, ice type and ice concentration. AVHRR measures in five different channels with a resolution of 1.1 km at nadir. Channel 1 $(0.58 - 0.68 \mu{m})$ and 2 $(0.73 - 1.10 \mu{m})$ measure reflected solar irradiance, and is mainly used to detect summertime leads since they require daylight \cite{Fetterer1993}. Channel 4 $(10.30 - 11.30) \mu{m}$ and 5 $(11.50 - 12.50) \mu{m}$ measures radiated thermal infrared and is used during the Arctic winter either in isolation as anomalous brightness temperature values \cite{Fetterer1993} or in combination as thermal contrasts \cite{Lindsay1995} to detect leads.

We selected observations from the NSIDC-0026 AVHRR Leads-ARI Polar Gridded Brightness Temperatures data record \cite{Fetterer2003} which were manually investigated by \cite{Fetterer1993} to construct relatively cloud free, humanly curated scenes containing leads between 1988 and 1992. The collected scenes aim to provide a benchmark for lead consistency at the beginning of our extended data record, assessing a combination of potential model-drift assuming data degradation occurs in older SSM/I records as well as data-drift due to the input data containing an inherent non-stationary climate signal.

The Moderate Resolution Imaging Spectroradiometer (MODIS) has been in operation since 2000 onboard the Terra and Aqua satellites. In order to evaluate our retrieved leads, we retrieve MODIS/Aqua L1B Calibrated Radiances \cite{MST2017} from which a true color composite (Band 1 $[0.645 \mu\text{m}]$, Band 4 $[0.555 \mu\text{m}]$ and Band 3 $[0.469 \mu\text{m}]$) can be constructed and used to visually identify leads during cloud free daylight conditions at 1 km resolution.

\subsection{Diffusion model description}
\subsubsection{Formalism of problem statement}\label{sec:methods-formalism}
Let $(X, Y) \sim p_\text{data}(x,y)$ denote paired low- and high-resolution observations of the same scene, inducing $p_\text{data}(y\mid x)$. The diffusion model learns $p_\theta(y\mid x) \approx p_\text{data}(y\mid x)$ and generates samples $Y^* \sim p_\theta(y\mid x)$. If $\theta$ converge to optimal values $\theta^*$ such that $p_{\theta^*}(y\mid x) = p_\text{data}(y\mid x)$, then the marginal $p_{\theta^*}(y)$ over $x$ becomes

\begin{equation}
	\begin{split}
		p_{\theta^*}(y) & = \int_x p_{\theta^*}(y\mid x)p_\text{data}(x)dx \\
		                & = \int_xp_\text{data}(y\mid x)p_\text{data}(x)dx \\
		                & = p_\text{data}(y)
	\end{split}
\end{equation}

Accordingly, we train a conditional downscaling model that sample high-resolution Tb fields $Y^*$ with distributional properties of the AMSR population $Y$ conditioned on SSM/IS inputs.

\subsubsection{Dataset preparation}\label{sec:methods-data-prep}
SSM/IS provides 19.3 GHz, 22.2 GHz and 37.0 GHz channels on a 25 km grid, and a higher-frequency channel on  12.5 km (85.5 GHz for SSM/I, 91.7 GHz for SSMIS). AMSR provides 18.7 GHZ, 23.8 GHz and 36.5 GHz on 12.5 km and 89 GHz on 6.25 km. We bilinearly interpolate the coarse inputs to the target grids and pair same-day daily means. The training-dataset spans 2003 - 2024 (daily), excluding the AMSR-E/AMSR2 gap. We use 2023 for validation and 2003 / 2024 for testing. Our trained model is applied to 1987 - 2002 and 2011, covering SSM/I-F8,F11,F13 and the AMSR-E/AMSR2 gap, where no ground truth AMSR exists. For 1987 - 1991 (SSM/I-F8) only 19.3, 22.2 and 37.0 GHz are available and reconstructed by a separate model.

SSM/IS channels are paired to the closet AMSR frequency, thus the model learns a joint bias-correction and downscaling task reflecting both instrument characteristics differences and support effects \cite{Woodcock1987, Atkinson2000}. Our dataset treats the SSM/I and SSMIS high-frequency channel as interchangeable (Supplementary Section \ref{sec:sup-pairing}). Spatial gaps from incomplete data coverage (polar hole, missing tracks) are filled with nearest neighbor interpolation. Frequently missing pixels concentrate at lower latitudes $(< 45^\circ\text{N})$, and scenes with more than 20\% missing pixels are discarded. All channels are standardized using the training-fold mean and standard deviation, scaling the data to similar variance as the noise $n \sim \mathcal{N}(0, \sigma^2\mathbf{I})$ such that $y_\text{noise} = y_\text{data} + [n_\text{max} \sim \mathcal{N}(0, \sigma_\text{max}^2\mathbf{I})] $ \cite{Karras2022}.

\subsubsection{Diffusion model architecture}\label{sec:methods-diffusion}
We adopt the Score-based Stochastic Differential Equation (Score SDE)/EDM diffusion formulation \cite{Song2020, Karras2022}. The diffusion process is formulated as a forward SDE $d\mathbf{x} = \mathbf{f}(\mathbf{x},t)dt + g(t)d\mathbf{w}$ which transforms the data to a simple Gaussian distribution. The diffusion model is tasked with estimating the reverse SDE score function $d\mathbf{x} = [\mathbf{f}(\mathbf{x},t) - g^2(t) \nabla_\mathbf{x}\log{p_t(\mathbf{x})}]dt + g(t)d\bar{\mathbf{w}}$ for all noise levels which generates new samples \cite{JMLR:v6:hyvarinen05a, Song2019} (Extended Data Fig. \ref{efig:method_overview}).

A U\textendash{}Vision Transformer (U\textendash{}ViT) \cite{Hoogeboom2023} is used as diffusion backbone to estimate the score function. The network extends a U\textendash{}Net encoder - decoder \cite{Ronneberger2015} with a ViT bottleneck \cite{Dosovitskiy2020}, leveraging Diffusion Transformer advances \cite{Peebles2022} without needing a latent prior known to suppress small spatial scales \cite{Rombach2021, Finn2024, Chase2026}. We accommodate for mixed resolution input-data with a multi-stage input design where 6.25 km features are concatenated with the 12.5 km pathway in a shared encoder \cite{Lin2016}, preserving channel specific information.

The different channel frequencies are gridded onto appropriate grid resolutions, which the diffusion model accounts for by modifying the U\textendash{}ViT to utilize multiple input layers at different stages that point towards a shared encoder. In the shared encoder, the 6.25 km top-down pathway is concatenated with the lateral connection of the 12.5 km input of the second stage \cite{Lin2016}, with concatenation chosen in favor of addition in order to preserve the uniqueness of each input-feature. The shared backbone has four ResNet blocks per encoder/decoder stage (32\,$\to$\,256 feature maps) with 512 feature maps, four transformer blocks and three attention heads in the ViT bottleneck. We use stochastic depth (0\,$\to$\,0.1) \cite{Huang2016}, and dropout $(p=0.1)$ in the transformer. We initialize the ViT with Adaptive layer norm Zero \cite{Peebles2022}.

\subsubsection{Model training}
Following EDM \cite{Karras2022}, we sample noise levels $\sigma \sim p_\text{noise}$ from a log-normal distribution $\ln{(\sigma)} \sim \mathcal{N}(P_\text{mean},P_\text{std}^2)$, and optimize the denoiser according to

\begin{equation}
	\mathbb{E}_{\sigma \sim p_\text{noise}}\mathbb{E}_{(x,y) \sim p_\text{data}}\mathbb{E}_{n \sim \mathcal{N}(0, \sigma^2\mathbf{I})} [||D_\theta(y + n | x; \sigma) - y||_2^2]
\end{equation}

We set all training and preconditioning parameters according to \cite{Karras2022}, except $\sigma_\text{data} = 1$ reflecting the standardization (Methods \ref{sec:methods-data-prep}). The network input is the mollified target $y + n$ where $n \sim \mathcal{N}(0, \sigma^2)$ with $\sigma \in [0, \sigma_\text{max}]$ and conditional SSM/IS. The network is conditioned on $\frac{1}{4}\ln{(\sigma)}$ during training, following a sinusoidal positioning embedding scheme \cite{Vaswani2017}.

We optimize for MSE with equal weight across the five output channels. Pixels originally missing in AMSR, but filled during preprocessing, are downweighted by a factor $\rho = 0.6$ which we found to regularize score-drift without replicating nearest neighbor interpolation artifacts.

\begin{equation}
	L = \frac{1}{5}(L_{19V} + L_{19H} + L_{23V} + L_{37V} + L_{89V}), \qquad L_k = \operatorname{MSE}(D_{\theta,i}^k, y_i^k)\times
	\begin{cases}
		\rho, & \text{filled}_i \\
		1,    & \text{else}
	\end{cases}
\end{equation}

Optimization uses AdamW \cite{Loshchilov2017} $(\text{max lr} = 1 \times 10^{-4}$) and we keep an exponential moving average $(\text{rate} = 0.9999)$ of the model weights. The learning rate is linearly warmed up for 5000 iterations $(1 \times 10^{-6}\, \to\, 1 \times 10^{-4})$, followed by a cosine decay back to $1 \times 10^{-6}$. We train for $10^5$ iterations, which at 28.4M parameters took $\sim 30.5$ hours on 16 AMD MI250X GPUs with a batch size of 3.

\subsection{Model inference}
After training the downscaling diffusion model, we can replace the score function with our trained denoiser in the reverse SDE which can then be solved to generate new samples from $p_\theta(y|x)$. Sampling from the reverse SDE can either be deterministic (probability flow ODE) or stochastic, with the clear benefit to deterministic sampling being faster sampling by requiring fewer evaluations of the neural backbone. However for this study we opted to use stochastic sampling, as it is noted in \cite{Song2020} that deterministic solvers tend to yield samples less representative of the target distribution, with reduced effective resolution a particular concern for our current application \cite{Heusel2017}. Moreover, the benefit of decreased computational cost is of less concern, as the extended data record is only generated once.

We generate samples from $p_\theta(y|x)$ using the second-order stochastic sampler introduced in \cite{Karras2022}. The stochastic sampler combines the deterministic probability flow ODE, with the Langevin diffusion SDE parameterized as a time-conditional parameter that injects fresh noise according to a predetermined schedule. In accordance with \cite{Karras2022}, we use 80 inference steps, which results in 160 neural function evaluations due to using a second order solver. We also set the amount of stochasticity added at each reverse step between $\left[S_\text{tmin} = 0.05, S_\text{tmax} = 50\right]$ to $S_\text{churn} = 40$. We refer to ensemble generation as the process of solving the reverse SDE from different and randomly sampled noise \cite{Song2020}, enforcing sample diversity through the noise initialization and stochasticity injected in the solver. Refer to \cite{Karras2022} Algorithm 2 for pseudocode. When performing inference on an NVIDIA H200 with 144 GB of VRAM, inference with 1 member takes $\sim 21$ s, while saturating the available VRAM to generate 12 ensemble members simultaneously takes $\sim 1$ min $20$ s. Moreover, in adhering to the limitations imposed by our available hardware, we restrict our diffusion reconstruction to an ensemble of 12 realizations.

\subsection{Baseline model}\label{sec:method_baseline}
To assess the added value of the generative diffusion framework, we add as baseline the U\textendash{}ViT used to estimate the score function as a standalone model. The U\textendash{}ViT represents a regression-based deterministic AI system trained with the MSE loss function, and as such learns to approximate the conditional mean $\mathbb{E}_{p_\text{data}(y | x)}[Y]$ of the high resolution target $Y$. Since deterministic models are trained to output the average of the plausible high resolution realizations that can be drawn from a low resolution input, small-scale features tend to be canceled out yielding perceptually blurry results \cite{Moser2024}. Hence, the deterministic model serves as a suitable baseline for assessing the added value of generative diffusion models, which is capable of realizing multiple high resolution reconstructions as well as synthesizing features unresolved by the input. In terms of model size, the baseline model contains 23.1 million trainable parameters.

The baseline model is trained for a maximum of 100 epochs, with the model achieving the lowest validation loss during training selected after training has concluded. The linear warmup is set to 5 epochs, such that it still corresponds to $5\%$ of the training time. We also drop the EMA of the trained weights, as the baseline model has a less stochastic training schedule. Nevertheless, all other hyperparameters are kept from the diffusion model training in order to provide the single-pass version of the backbone as a baseline.

\subsection{NASA Team SIC retrieval algorithm}
Following the approach of \cite{Roehrs2012} we only detect leads in regions of high SIC, thus excluding regions with less than 90\% SIC. We derive SIC from satellite or generated 19v, 19h, 23v and 37v GHz channels using the NASA Team algorithm \cite{Cavalieri1984}. The NASA Team algorithm was originally for use with Nimbus-7 SMMR radiances, and has been further modified with sensor-appropriate tiepoints to be compatible with radiances from modern SSM/IS and AMSR platforms. Hence polarization and spectral gradient ratios for tiepoints and weather filtering is tuned specifically for each sensor. For explicitly stated tiepoints and gradient thresholds used for this study refer to (Extended Data Table \ref{etab:2}), note that AMSR-E and AMSR2 share tiepoints. Throughout this study, reconstructed AMSR-like brightness temperatures from our downscaling diffusion model are assumed to attain the radiometric properties of AMSR. Thus we apply AMSR-calibrated tiepoints when retrieving SIC from our reconstructions.

Originally developed for SMMR-derived data, the NASA Team algorithm calculates SIC by comparing and distinguishing observed radiance values with known sea ice, ocean and surface signatures. Given the discrepancy between open water and sea ice radiances at all wavelengths, \cite{Cavalieri1984} define the polarization ratio $\text{PR} = \frac{T_b(19V) - T_b(19H)}{T_b(19V) + T_b(19H)}$ and spectral gradient ratio $\text{GR(37/19)} = \frac{T_b(37V) - T_b(19V)}{T_b(37V) + T_b(19V)}$ which are used with predefined tiepoints for different surface types (open water, FYI, MYI), channels and sensors to assign a SIC value. Finally, a weather filter based on the spectral gradient ratio between the 23 GHz and 19 GHz channels $\text{GR}(23/19)$ is applied to remove spurious SIC estimates which could be a result of observed atmospheric effects. Since the NASA Team algorithm has different tiepoints for different sensors, we process each satellite record independently.

We do not apply a land-spillover correction to the NASA Team estimated SIC values. Additionally. SIC is limited to the sea ice regions established by \citep{Meier2023}, censoring any spurious SIC signals that could occur outside the broadly accepted regional definitions. 
\subsection{Thin Ice Concentration lead detection algorithm}\label{sec:methods-tic}
The work of \cite{Roehrs2012} used the properties of brightness temperatures at 89v GHz and 19v GHz from AMSR-E imagery to identify thin ice signatures (new ice, nilas and pancake ice) and subsequently detect leads. AMSR-E/2 measures passive microwave radiances, thus observations are available regardless of cloud cover and light conditions. However the sensor footprint of the 89 GHz channel of AMSR-E is 6 km $\times$ 4 km, which yields a coarser nominal resolution of 6.25 km compared to MODIS which has been routinely used for lead detection at around 1 km resolution with clear sky requirements. Since the thin ice retrieval algorithm is sensitive to summer surface melt, we restrict our analysis of detected leads to wintertime conditions (November - April).

Following \cite{Roehrs2012} we define the brightness temperature ratio $r = \frac{T_b(89V)}{T_b(19V)}$. In order to separate the lead signal from thick ice, brightness temperature ratio anomalies are calculated as $r^{'} = r - \text{Median}_w\left(r\right)$ with $w$ defining the window size of a median filter. The size of the median filter was optimized in order to detect broad leads, yet distinguish between leads and polynyas ensuring the latter are not falsely detected as a lead. Finally, TIC is obtained with the following expression

\begin{equation}
	TIC = \begin{cases}
		1                                             & \text{if } r^{'} > r_{100}^{'} \\
		0                                             & \text{if } r^{'} < r_0^{'}     \\
		\frac{r^{'} - r_0^{'}}{r_{100}^{'} - r_0^{'}} & \text{otherwise}
	\end{cases}
\end{equation}

where $r_0^{'}$ and $r_{100}^{'}$ are precomputed tiepoints set to $0.015$ and $0.05$ respectively, and $w = 7$.

Finally, we apply several post-processing techniques to reduce spurious signals, in line with \cite{Li2022}. We require detected leads to have $TIC > 1\%$ and singular lead pixels are removed. Following the approach of \cite{Ivanova2016}, all grid cells 12.5 km (two grid cells) from land are excluded to avoid coastal contamination, at the potential expense of censoring coastal polynyas. Finally the reconstructed NASA Team SIC field is used to determine regions with closed ice cover $(\text{SIC} > 90\%)$ and subsequently where to apply the TIC detection algorithm for the brightness temperature records.

\subsection{Description of lead properties}
In order to describe the characteristics of derived leads beyond qualitative assessments, we provide two metrics. To assess the fraction of the closed ice cover covered by leads, we define the lead fraction as the pixel-wise sum of leads divided by the total number of pixels constituting the closed ice cover $(\text{SIC} > 90\%)$. By this definition, we ensure that the lead fraction is normalized by the extent of the closed ice cover, and as such can be compared despite the non-stationarity of the sea-ice extent.

Lead frequency is expressed as the sum of lead occurrences divided by number of observations for a prescribed time-period.

Lead geometry is expressed according to \citep{Li2022}. For a given binary domain consisting of detected leads, unique leads are defined by their 8-connected neighborhood. For each unique lead $k$, the length is defined as

\begin{equation}
	L_k = \frac{a_0N_k}{w_k}
\end{equation}

with $a_0$ denoting the pixel resolution, $N_k$ the number of pixels and $w_k$ the mode of the number of pixels constituting the shortest span for each interior lead pixel. We further define the daily mean lead width as

\begin{equation}
	W = \frac{S}{\sum{L_k}}
\end{equation}

where $S = a_0^2 \sum{N_k}$ is the area constituted by all lead-assigned pixels.

\subsection{Power Spectral Density}
We characterize sample realism and spatial spectral content of satellite retrievals with the radially averaged and detrended spatial power spectrum. When aggregating the power spectrum over the test periods, we also compute the mean-spectrum together with its 95\% confidence interval. Because successive samples are temporally autocorrelated, the standard error at each wavelength was computed using an effective sample size $n_\text{eff} = \frac{n}{\tau}$ where n is the true sample size and $\tau = 1 + 2\sum_{k=1}^K \rho_k$ and $\rho_k$ is the autocorrelation at lag $k$.

\subsection{Skill scores}
Our reconstruction is quantitatively analyzed with the annual mean Wasserstein distance and root mean square error (RMSE). The Wasserstein distance is a distance function between two probability distributions that measures the minimum cost of converting one distribution into another. For one-dimensional brightness-temperature distributions, expressed in terms of cumulative distribution functions $U(\text{T}_\text{b})$ and $V(\text{T}_\text{b})$, the Wasserstein distance is defined as

\begin{equation}
	\text{Wasserstein}_1 = \int_{-\infty}^{\infty}|U(\text{T}_\text{b}) - V(\text{T}_\text{b})| \mathrm{d}\text{T}_\text{b}
\end{equation}

We assess the overall accuracy of our reconstructed radiances with the RMSE

\begin{equation}
	RMSE = \sqrt{\frac{1}{N}\sum_i(D_{\theta,i} - y_i)^2}
\end{equation}

with $i$ denoting the spatial index and $N$ the number of grid points.

\subsection{Probabilistic ensemble reliability evaluation}
In order to assess whether the uncertainty from our reconstructed ensemble is well represented by the ensemble spread, we analyze the binned spread-skill correlation for RMSE as well as compare the Integrated Ice Edge Error (IIEE) skill with the IIEE spread.

For the binned spread skill measurement, we assign 30 linearly spaced dispersion bins and average the ensemble mean RMSE in each bin which is then correlated with the bin ensemble standard deviation. From this, it can be investigated whether a model approaches optimal ensemble dispersion through perfect spread-skill correlation. If the ensemble spread is under- or over estimated relative to the ensemble error, the diffusion model will explore too few or predict too many possible high-resolution scenarios respectively.

Since diffusion models reconstruct different spatial scales at different noise levels during inference \cite{Ho2020}, we used the sea-ice edge as a semantic proxy for large-scale structure, which should be recovered earlier than fine-scale, pixel-level features. With this measurement, we aim to describe the uncertainty of a non-pixel level feature, assessing the reliability at an earlier stage in the reverse diffusion process. To measure the accuracy of our reconstructed sea-ice edge, we compute the IIEE \cite{Goessling2016} which is defined as the pixel-wise sum of disagreements between a predicted and observed sea-ice extent $(\text{SIC} \geq 15\%)$. We define skill-IIEE as the IIEE between the diffusion ensemble mean and AMSR sea-ice extent, and spread-IIEE is the mean IIEE between each diffusion ensemble member around the ensemble mean.

\backmatter

\bmhead{Acknowledgements}
The authors would like to thank Dennis Fremstad and Tobias Mellum for discussions that led to the initiation of this work.

\section*{Declarations}
\subsection{Funding}
This work has been supported by the DigitalSeaIce\textendash{}Multi-scale integration and digitalization of Arctic sea ice Observations and prediction models project, which is funded by the Research Council of Norway under contract 328960.

The authors acknowledge support by the Research Council of Norway through Arctic Ocean 2050 project.

The authors acknowledge the EuroHPC Joint Undertaking for awarding this project access to the EuroHPC supercomputer LUMI, hosted by CSC (Finland) and the LUMI consortium through a EuroHPC Regular Access Call.

\subsection{Author contribution}
A.F.K. conceived the study, managed and conducted the experiments, collected and prepared the datasets, developed the diffusion model, prepared the figures and led the writing with review and revision contributions from all authors. M.M. designed and interpreted downstream sea ice applications. C.P. guided the development, training and analysis of the diffusion model and interpreted reconstructed radiances. M.C.J. conducted the initial investigations on diffusion downscaling. T.L. advised on dataset preparation and pairing, and facilitated the sea-ice concentration retrievals.

\subsection{Competing interests}
The authors declare no competing interests.

\subsection{Corresponding Author}
Correspondence to Are Frode Kvanum

\subsection{Data availability}
A snapshot of the datasets generated and analysed during the current study are available in the Zenodo repository, (\url{https://zenodo.org/records/24721870}). Full access to the generated and analysed datasets will be provided via a public repository upon publication.

The datasets used in this paper cover observational satellite radiances from SSM/I, SSMIS, AMSR-E, AMSR2, MODIS and AVHRR. The SSM/I and SSMIS data are provided by NSIDC through the NSIDC-0001 Version 6 data set (\url{https://nsidc.org/data/nsidc-0001/versions/6}). Similarly, AMSR-E and AMSR2 are provided by NSIDC through the AMSR Unified (AU\_SI12/AU\_SI6) Version 1 data sets (\url{https://nsidc.org/data/au_si12/versions/1}, \url{https://nsidc.org/data/au_si6/versions/1}). The MODIS data is sourced from three data sets, MYD02HKM Version 6.1 (\url{https://www.earthdata.nasa.gov/data/catalog/laads-myd02hkm-6.1}), MYD03 Version 6.1 (\url{https://www.earthdata.nasa.gov/data/catalog/laads-myd03-6.1}) and MYD29 Version 6.1 (\url{https://nsidc.org/data/myd29/versions/61}). All aforementioned datasets are available to download with the NASA earthaccess library. Finally, AVHRR scenes are provided by NSIDC from NSIDC-0026 Version 1 (\url{https://nsidc.org/data/nsidc-0026/versions/1}).

\subsection{Code availability}
The code for reproducing the results of this paper is available at \url{https://github.com/AreFrode/reconstructing-seaice}. The repository also provides instructions for accessing the reconstructed data record, as well as training and generating results with pretrained model checkpoints.

\begin{appendices}

	\section{Extended data Figures and Tables}\label{sec:A1}

	\begin{figure}[!htbp]
		\centering
		\includegraphics[width=\textwidth]{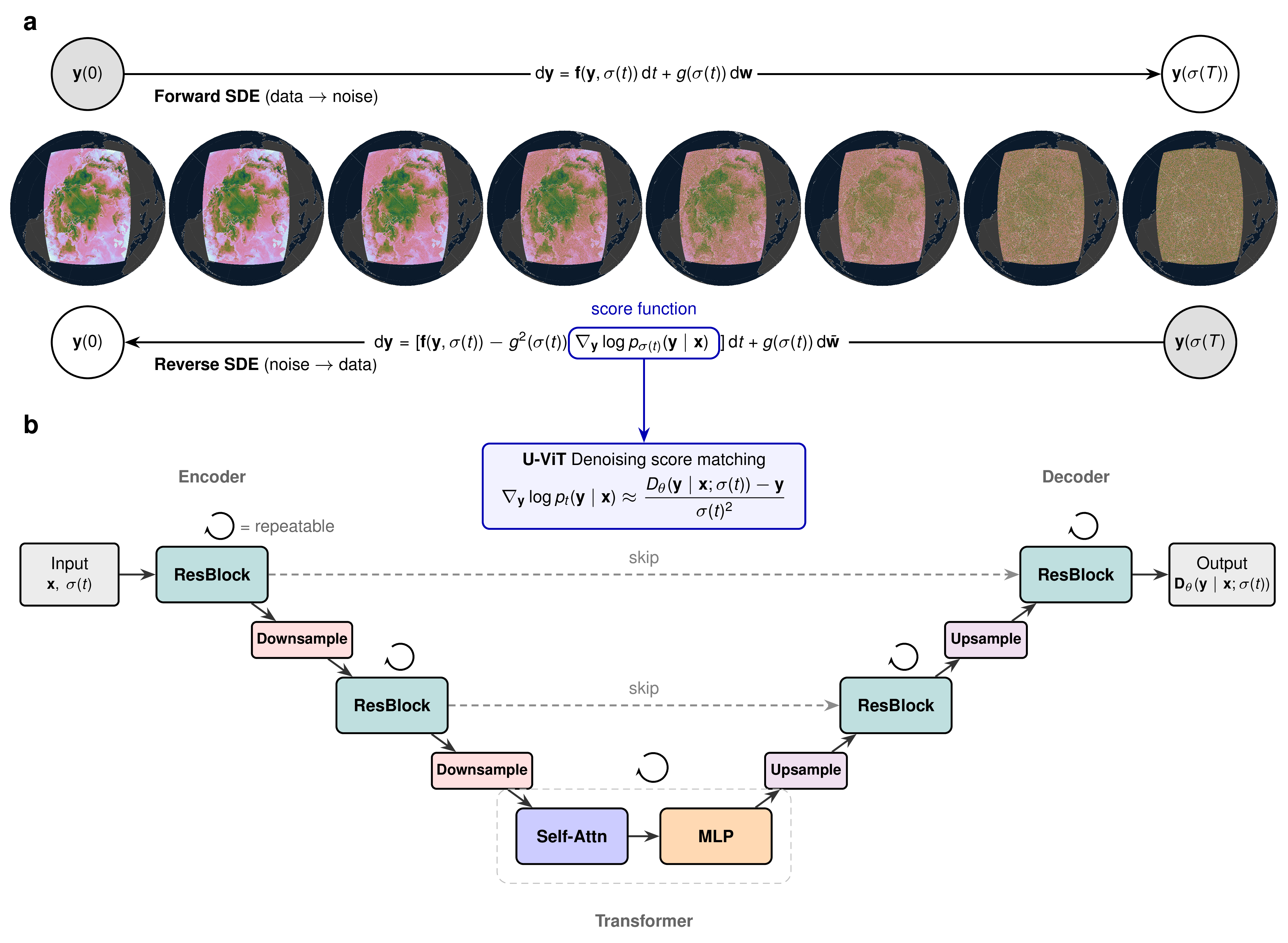}
		\caption{\textbf{Schematic overview of Diffusion model training and sampling} \textbf{a} AMSR-like brightness temperature is generated from Gaussian distributed noise which is iteratively refined by a denoising neural network until it matches a true AMSR measurement. \textbf{b} The score function is learned by a U\textendash{}ViT through denoising score matching. For reference, the notation of \citep{Karras2022} is followed, and the diffusion process is continuous in time-dependent noise with a noise-scheduler $\sigma{(t)}$.}
		\label{efig:method_overview}
	\end{figure}

	\begin{figure}[!htbp]
		\centering
		\includegraphics[width=\textwidth]{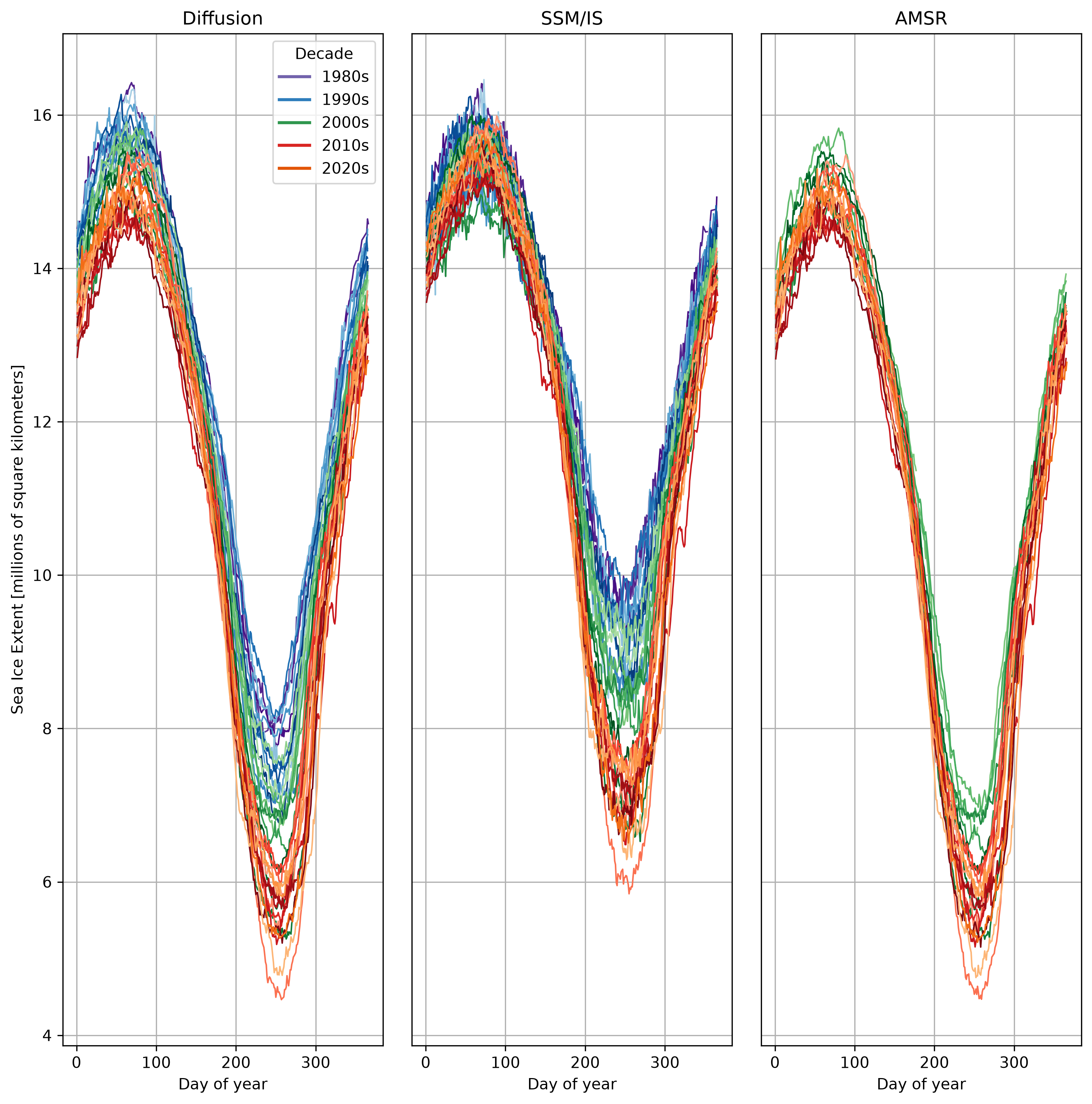}
		\caption{\textbf{Comparison of sea-ice extent measured by our reconstructed record, SSM/IS and AMSR}. Decadal sea-ice extent $(SIC \geq 15\%)$ throughout the duration of our reconstructed data record. Unique colors indicate different decades, whereas opacity corresponds to a single year from transparent to opaque. For the diffusion model, only a single member has been considered.}
		\label{efig:sie}
	\end{figure}
    
	\begin{figure}[!htbp]
		\centering
		\includegraphics[width=\textwidth]{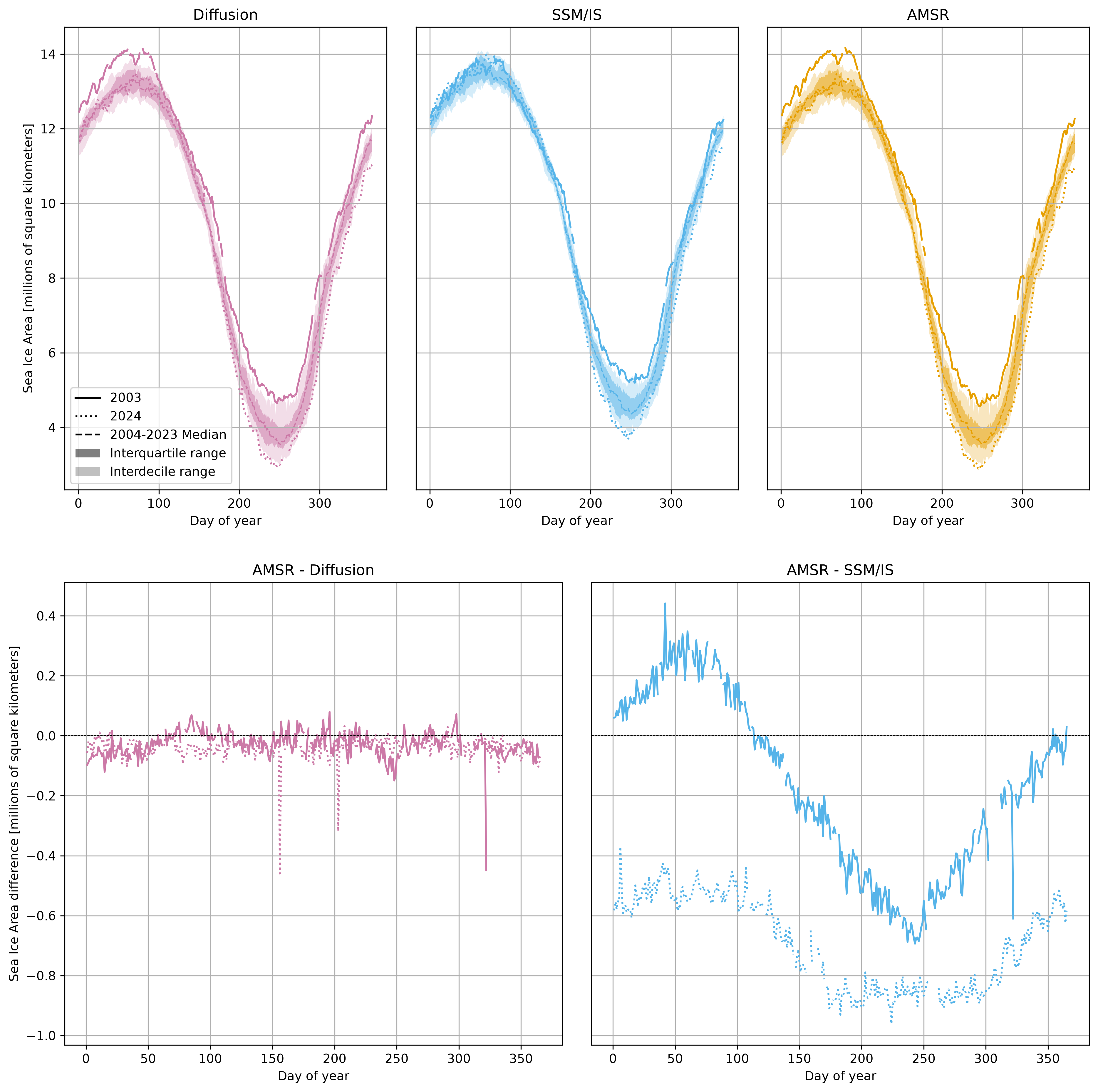}
		\caption{\textbf{Comparison of sea-ice area measured by our reconstructed record, SSM/IS and AMSR}. The top row shows decadal sea-ice area for the duration of the training dataset, with the two test years shown explicitly. Daily sea-ice area difference between our diffusion model and SSM/IS and AMSR is shown in the bottom row, for the two test years. For the diffusion model, only a single member has been considered.}
		\label{efig:sia}
	\end{figure}

	\begin{figure}[!htbp]
		\centering
		\includegraphics[width=\textwidth]{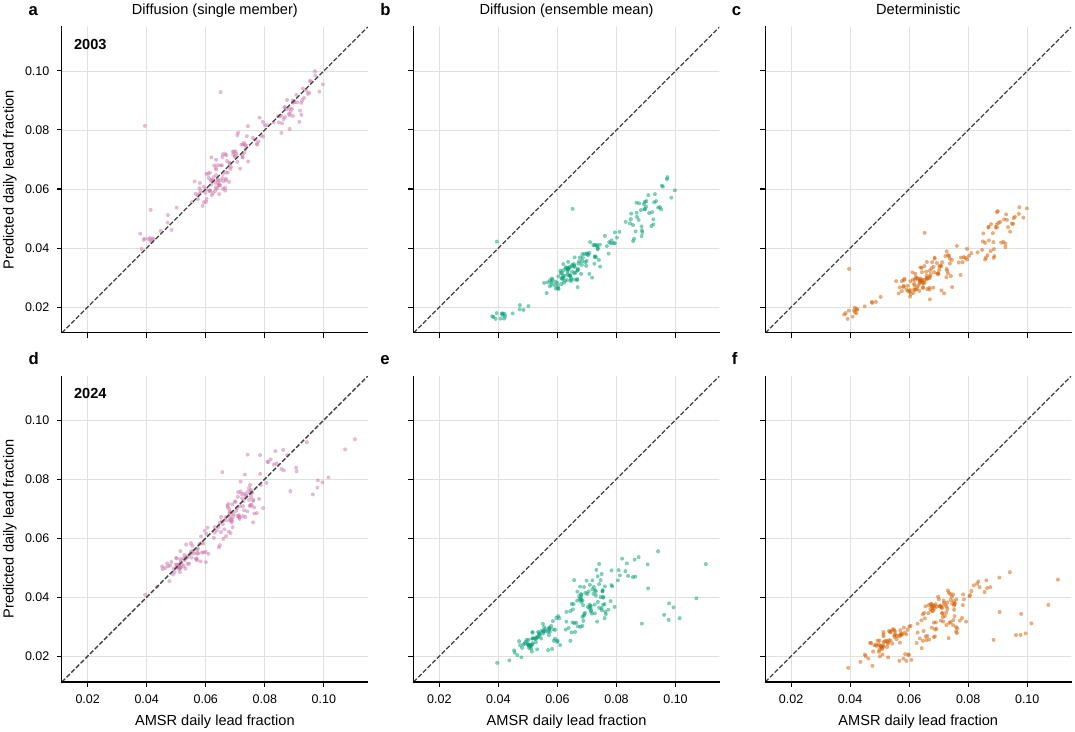}
		\caption{\textbf{Diffusion reconstructs realistic lead fraction patterns} Scatterplots of daily lead fraction for the two test periods 2003 and 2024, for Diffusion (single member) (\textbf{a,d}), Ensemble mean (\textbf{b,e}) and Deterministic U\textendash{}ViT (\textbf{c,f}). The Diffusion model deviates from the true target by $1\%$, followed by $48\%$ for the Ensemble mean and $53\%$ for the Deterministic U\textendash{}ViT.}
		\label{efig:scatter}
	\end{figure}

	\begin{figure}[!htbp]
		\centering
		\includegraphics[width=\textwidth]{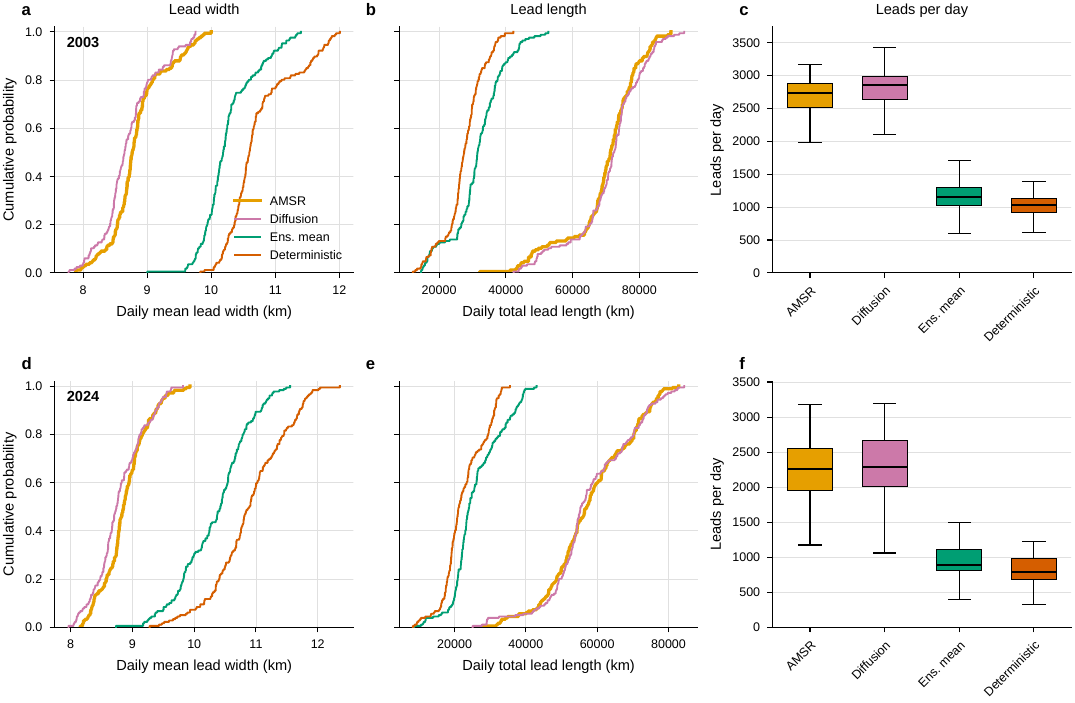}
		\caption{\textbf{The deterministic U\textendash{}ViT detects fewer and wider leads} Empirical CDF of daily mean lead width (\textbf{a,d}) and daily total lead length (\textbf{b,e}) as well as boxplots (median, interquartile range and whiskers) (\textbf{c,f}). Rows denote the two test periods 2003 and 2024.}
		\label{efig:lead-stats}
	\end{figure}

	\begin{figure}[!htpb]
		\centering
		\includegraphics[width=\textwidth]{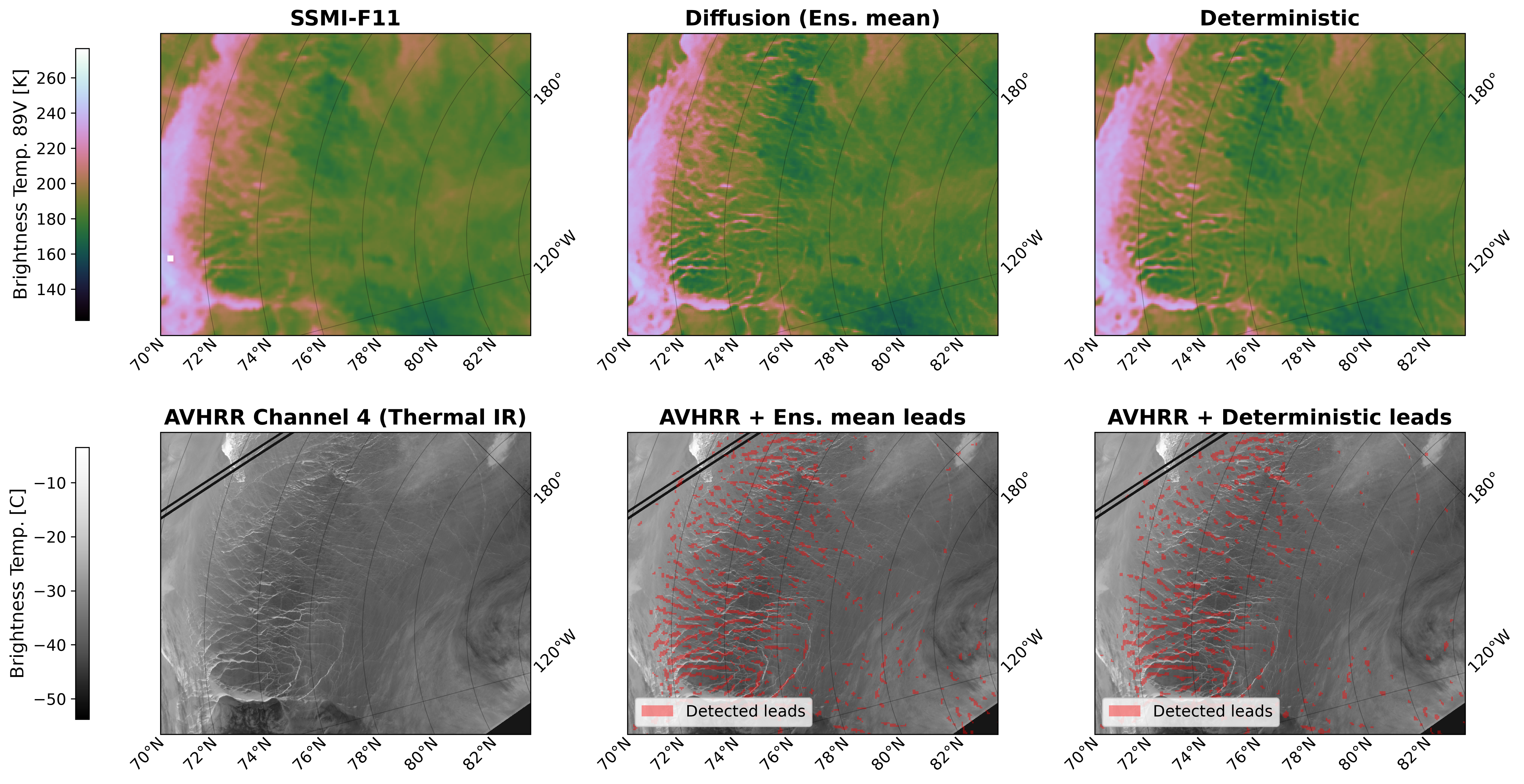}
		\caption{\textbf{Retrieved leads from Diffusion Ensemble Mean and Deterministic U\textendash{}ViT} Same as (Fig. \ref{fig:4} bottom row) but for Diffusion (Ens. mean) and Baseline U\textendash{}ViT, 20th of January 1992. (Top row) Tb 89v GHz comparison over the Beaufort Sea. (Bottom row) AVHRR Channel 4 retrieval for the same scene, with detected leads from Diffusion (Ens. mean) and U\textendash{}ViT overlaid.}
		\label{efig:det_ens_leads}
	\end{figure}

    \begin{table}[t]
	   \caption{RMSE score computed against target AMSR across Diffusion, baseline and input-data for the two held-out test years 2003 and 2024. The best score per variable and year is shown in bold.}\label{etab:rmse}
	   \begin{tabular}{@{}lcccc@{}}
		  \toprule
		         & Diffusion (Ens. mean) & Diffusion (single member) & U\textendash{}ViT         & SSM/IS \\
		\midrule
		\multicolumn{5}{@{}l}{\textit{2003}}                                                  \\
		19v (K)  & \textbf{2.83}         & 3.76                      & 2.97          & 5.41   \\
		19h (K)  & \textbf{4.80}         & 6.40                      & 5.05          & 10.24  \\
		23v (K)  & 3.00                  & 3.94                      & \textbf{2.96} & 5.34   \\
		37v (K)  & \textbf{3.72}         & 4.90                      & 3.74          & 5.80   \\
		89v (K)  & 5.19                  & 7.07                      & \textbf{4.83} & 6.21   \\
		sic (\%) & \textbf{1.64}         & 2.00                      & 1.74          & 2.87   \\

		\midrule
		\multicolumn{5}{@{}l}{\textit{2024}}                                                  \\
		19v (K)  & \textbf{2.95}         & 4.00                      & 3.25          & 7.07   \\
		19h (K)  & \textbf{5.29}         & 7.20                      & 5.81          & 11.48  \\
		23v (K)  & \textbf{3.11}         & 4.14                      & 3.22          & 6.41   \\
		37v (K)  & \textbf{3.74}         & 5.01                      & 3.94          & 6.49   \\
		89v (K)  & 4.79                  & 6.36                      & \textbf{4.60} & 5.80   \\
		sic (\%) & \textbf{1.64}         & 1.98                      & 1.76          & 3.41   \\

		\botrule
	   \end{tabular}
    \end{table}

	\begin{table}[t]
		\caption{Annual mean Wasserstein distance between Diffusion (Ensemble mean, single member), deterministic baseline, and input SSM/IS to the AMSR target distribution. Lower values indicate closer agreement with the target distribution. The best value for each channel is in bold.}\label{etab:wd}
		\begin{tabular}{@{}lcccc@{}}
			\toprule
			         & Diffusion (Ens. mean) & Diffusion (single member) & U\textendash{}ViT         & SSM/IS \\
			\midrule
			\multicolumn{5}{@{}l}{\textit{2003}}                                                  \\
			19v (K)  & 0.40                  & 0.37                      & \textbf{0.32} & 1.16   \\
			19h (K)  & 0.59                  & 0.54                      & \textbf{0.52} & 3.36   \\
			23v (K)  & 0.43                  & 0.40                      & \textbf{0.27} & 1.75   \\
			37v (K)  & 0.52                  & 0.44                      & \textbf{0.39} & 1.59   \\
			89v (K)  & 0.72                  & 0.99                      & \textbf{0.47} & 1.86   \\
			sic (\%) & 0.33                  & \textbf{0.10}             & 0.15          & 1.28   \\

			\midrule
			\multicolumn{5}{@{}l}{\textit{2024}}                                                  \\
			19v (K)  & 0.36                  & 0.34                      & \textbf{0.29} & 3.63   \\
			19h (K)  & 0.53                  & \textbf{0.45}             & 0.53          & 4.13   \\
			23v (K)  & 0.42                  & 0.40                      & \textbf{0.28} & 3.14   \\
			37v (K)  & 0.47                  & 0.39                      & \textbf{0.34} & 3.06   \\
			89v (K)  & 0.69                  & 0.85                      & \textbf{0.43} & 1.90   \\
			sic (\%) & 0.28                  & \textbf{0.10}             & 0.20          & 1.32   \\

			\botrule
		\end{tabular}
	\end{table}

	\begin{table}[t]
		\caption{The first column indicates which satellite platform and sensor a variable belongs to, and if the channel is shared between all instruments for a given platform or only measured by specific instruments. Channel name specifies radiance as denoted in the NSIDC data record. The polarization column refers to which polarization, or if both, are used as part of the training dataset. With gridded resolution, we refer to the spatial resolution at which the brightness temperature measurements are gridded to in their respective data record. The role of a variable is whether it is used as conditioning input, or something the model is trained to predict.}\label{etab:1}
		\begin{tabular}{@{}ccccc@{}}
			\toprule
			Sensor        & Channel name & Polarization        & Gridded resolution & Role      \\
			\midrule
			SSM/IS        & 19.3 GHz     & Vertical/Horizontal & 25 km              & Input     \\
			SSM/IS        & 22.2 GHz     & Vertical            & 25 km              & Input     \\
			SSM/IS        & 37.0 GHz     & Vertical            & 25 km              & Input     \\
			SSM/I-F11-F13 & 85.5 GHz     & Vertical            & 12.5 km            & Input     \\
			SSMIS         & 91.7 GHz     & Vertical            & 12.5 km            & Input     \\
			\midrule
			AMSR          & 18.7 GHz     & Vertical/Horizontal & 12.5 km            & Predicted \\
			AMSR          & 23.8 GHz     & Vertical            & 12.5 km            & Predicted \\
			AMSR          & 36.5 GHz     & Vertical            & 12.5 km            & Predicted \\
			AMSR          & 89.0 GHz     & Vertical            & 6.25 km            & Predicted \\
			\botrule
		\end{tabular}
	\end{table}

	\begin{table}[t]
		\caption{Brightness temperature tiepoints (K) for open water (OW), first-year ice (FY) and multi-year ice (MY) at 19\,GHz H, 19\,GHz V and 37\,GHz V polarizations, together with Gradient thresholds for the NASA Team weather filtering.}\label{etab:2}
		\begin{tabular}{@{}lccccccccccc@{}}
			\toprule
			       & \multicolumn{3}{@{}c@{}}{19H} & \multicolumn{3}{@{}c@{}}{19V} & \multicolumn{3}{@{}c@{}}{37V} & \multicolumn{2}{@{}c@{}}{Gradient Threshold}                                                         \\
			\cmidrule(lr){2-4}\cmidrule(lr){5-7}\cmidrule(lr){8-10}\cmidrule(l){11-12}
			Sensor & OW                            & FY                            & MY                            & OW                                           & FY    & MY    & OW    & FY    & MY    & 3719  & 2319  \\
			\midrule
			F08    & 113.2                         & 235.5                         & 198.5                         & 183.4                                        & 251.5 & 222.1 & 204.0 & 242.0 & 184.2 & 0.050 & 0.045 \\
			F11    & 113.6                         & 235.3                         & 198.3                         & 185.1                                        & 251.4 & 222.5 & 204.8 & 242.0 & 185.1 & 0.050 & 0.045 \\
			F13    & 114.4                         & 235.4                         & 198.6                         & 185.2                                        & 251.2 & 222.4 & 204.8 & 242.0 & 185.1 & 0.050 & 0.045 \\
			F17    & 113.4                         & 232.0                         & 196.0                         & 184.9                                        & 248.4 & 220.7 & 207.1 & 242.3 & 188.5 & 0.050 & 0.045 \\
			F18    & 113.4                         & 232.0                         & 196.0                         & 184.9                                        & 248.4 & 220.7 & 207.1 & 242.3 & 188.5 & 0.050 & 0.045 \\
			\midrule
			AMSR-E & 111.8                         & 232.0                         & 196.6                         & 181.3                                        & 248.7 & 220.0 & 203.1 & 239.0 & 185.3 & 0.050 & 0.045 \\
			AMSR2  & 111.8                         & 232.0                         & 196.6                         & 181.3                                        & 248.7 & 220.0 & 203.1 & 239.0 & 185.3 & 0.050 & 0.045 \\
			\botrule
		\end{tabular}
	\end{table}

    \section{Supplementary Discussion}
    \subsection{Pairing SSM/I 85.5 GHz and SSMIS 91.7 GHz}\label{sec:sup-pairing}
    During dataset preparation, we treat the high-frequency channel in SSM/I and SSMIS as the same channel. SSMIS replaced the previous high-resolution frequency sensor aboard the SSM/I platform (Extended Data Table \ref{etab:1}), nevertheless the new sensor still measures within the same atmospheric window as the old sensor and as such the vast majority of differences to previous SSM/I platforms range between $0.5 - 2\text{K}$ \cite{Meier2021}. As a sensitivity analysis, we compared our diffusion model under the default dataset preparation strategy to a diffusion model trained with only inputs from SSM/I F13, consequently reducing the training dataset by $84.4\%$. Our results are not unanimous in terms of which dataset preparation strategy is ideal. In terms of reconstruction realism (Power spectral density) the change is not significant (Not shown). However, in terms of lead retrievals, the model trained only on SSM/I F13 underestimates AMSR leads by $9\%$ with a tight scatter $(\text{r} = 0.94)$ in 2003. Conversely, generalization to the 2024 SSMIS test fold was weaker as the variance increased $(\text{r} = 0.7)$. We note the present data discrepancy for future reference, with frequency synthesis \cite{Andersson2010} a potential pathway for input sensor alignment, but consider our current dataset preparation strategy suitable for the needs required by this study.
    
    \subsection{MODIS Potential leads algorithm}\label{sec:sup-pot-leads}
    In Fig. \ref{fig:4} \textbf{b}, we display Potential leads derived from MODIS. Although leads derived from MODIS do exist, we did not find a product which covered our testing fold of 2024. Thus, we derived Potential leads following the description of \cite{Reiser2020} as MODIS ice surface temperature \cite{Hall2021} anomalies. Specifically, we process the ice surface temperature field with a $51 \times 51$ window, and identify potential leads as pixels which are significantly warmer than the local neighborhood defined by the window. As noted by \cite{Reiser2020}, potential leads can also contain temperature anomalies not associated with leads. We limited the implementation of potential leads to stages which contrast significant brightness temperature anomalies, and consider a refined implementation beyond the scope of this paper. Nevertheless. it is noted that further processing as performed in \cite{Reiser2020} filter artifacts from derived potential leads.

    Comparing potential leads from the MODIS scene with AMSR2 reveals leads narrower than those resolved by the TIC algorithm (Section \ref{sec:methods-tic}). Nevertheless, wider leads detected in the MODIS scene tend to be accurately mapped by the TIC algorithm, which supports the findings in \cite{Roehrs2012} that the passive-microwave observations gridded to 6.25 km support lead retrievals as wide as 3.125 km. Although both retrieval algorithms tend to agree that leads occur in the East Greenland Sea, neither AMSR-based lead field follow the dense lead concentration retrieved $\sim82^\circ \text{N}$ from MODIS, which might illustrate the spatial limitations of detecting leads from passive microwave retrievals. Moreover, MODIS lead retrievals appear sensitive to cloud cover, as illustrated by the left side of the panels in (Fig. \ref{fig:4} \textbf{b}) where clouds obfuscate lead-structures detected from passive microwave radiances.




\end{appendices}


\bibliography{sn-bibliography}

\end{document}